\documentclass[journal]{IEEEtran}
\usepackage[T1]{fontenc}
\usepackage{xcolor}
\definecolor{subsectioncolor}{gray}{0}
\definecolor{nblue}{gray}{0}
\usepackage{cite}
\usepackage{amsmath,amssymb,amsfonts}
\usepackage{graphicx}
\usepackage{booktabs}
\usepackage{array}
\usepackage{multirow}
\graphicspath{{figures/}}
\usepackage[caption=false,font=footnotesize]{subfig}
\usepackage{stfloats}
\usepackage{placeins}
\usepackage{url}
\usepackage{algorithm,algorithmic}
\usepackage{hyperref}
\hypersetup{hidelinks, pdfauthor={Wenxuan Wang}, pdftitle={Multiple-Hypothesis Tracking for Three-Dimensional Ultrasound Localization Microscopy at Reduced Volume Rates}}
\usepackage{textcomp}
\makeatletter
\newcommand{\restoreafterheading}{\@afterheading}
\makeatother
\newcommand{\mixedcasetablecaption}[1]{\caption{#1}}
\def\BibTeX{{\rm B\kern-.05em{\sc i\kern-.025em b}\kern-.08em
    T\kern-.1667em\lower.7ex\hbox{E}\kern-.125emX}}

\begin{document}
\bstctlcite{IEEEexample:BSTcontrol}
\title{Multiple-Hypothesis Tracking for Three-Dimensional Ultrasound Localization Microscopy at Reduced Volume Rates}

\author{\makebox[\textwidth][c]{%
Wenxuan~Wang, Ou~Hou, Rujie~Xing, Qiaohui~Yu, Siyu~Li, Shiyuan~Sun, Zijie~Sun, and Zeng~Zhang}%
\thanks{This work was supported by the National Natural Science Foundation of
China under Grants 62401368 and 82530066. (Corresponding author: Zeng Zhang.)}
\thanks{Wenxuan Wang, Ou Hou, Rujie Xing, Qiaohui Yu, Siyu Li, Shiyuan Sun, Zijie Sun, and Zeng Zhang are with the
School of Biomedical Engineering and State Key Laboratory of Advanced Medical
Materials and Devices, ShanghaiTech University, Shanghai 201210, China
(e-mail: zhangzeng@shanghaitech.edu.cn).}}

\markboth{Preprint}%
{Wang \MakeLowercase{\textit{et al.}}: MHT for 3D ULM at Reduced Volume Rates}

\maketitle

\begin{abstract}
\hyphenpenalty=200
In three-dimensional (3D) ultrasound localization microscopy (ULM), hardware
and data throughput often force reduced volume rates, and the resulting larger
inter-volume displacement makes microbubble tracking ambiguous. Pairwise
trackers decide each link from two consecutive volumes and cannot correct it
later. We present 3D-MHT, a ULM-specific multiple-hypothesis tracker that
compares competing trajectories over four consecutive volumes and uses global
optimization to resolve association ambiguities at reduced volume rates. We
evaluated 3D-MHT on eight simulated vascular trees at bubble concentrations
from 25 to 100~bubbles/cm\textsuperscript{3} and volume rates from 250 to
62.5~Hz. Its advantage increased at lower volume rates and higher
concentrations, with higher track purity and lower velocity errors than
Kalman-filtered Hungarian and Hungarian tracking in all tested conditions
(\mbox{\boldmath$P \le 0.013$}). On public awake mouse-brain data, 3D-MHT
retained greater consistency in vascular reconstructions and microbubble
associations after a fourfold reduction from 250 to 62.5~Hz. Its mean speed
differed from its 250-Hz reference by 9\%, compared with 35\% and 47\% for the
two compared methods. Batched localization on a graphics processing unit (GPU)
and C++ tracking achieved a combined throughput of ${\sim}$7800 volumes/s on in
vivo data with about 150~microbubbles/cm\textsuperscript{3}.
Overall, 3D-MHT could ease the hardware, data, and processing demands of 3D
ULM.
\end{abstract}

\begin{IEEEkeywords}
3D ultrasound localization microscopy, microbubble tracking,
multiple-hypothesis tracking, reduced volume rate.
\end{IEEEkeywords}
\IEEEpeerreviewmaketitle

\section{Introduction}
\label{sec:intro}
\IEEEPARstart{U}{ltrasound} localization microscopy (ULM) produces super-resolved maps of microvascular structure and blood-flow velocity beyond the acoustic diffraction limit by localizing and tracking individual microbubbles and accumulating their trajectories~\cite{errico2015ultrafast, dencks2023ultrasound, couture2018ultrasound}. Although ULM has been applied to the brain~\cite{demene2021transcranial, renaudin2022functional, lin2024super, li2026clinically}, kidneys~\cite{denis2023sensing, chabouh2024whole}, and tumors~\cite{opacic2018motion}, most studies remain limited to 2D imaging and therefore capture only in-plane vascular structure and flow. By following microbubbles throughout a three-dimensional vascular network, volumetric ULM resolves both vessel geometry and all three velocity components, enabling whole-organ microvascular imaging~\cite{chabouh2024whole, haidour2025multi}.

Achieving this volumetric coverage with matrix arrays, however, requires balancing hardware cost against acquisition rate. In rodent-brain ULM studies, for example, the 1024 elements of a 32\,\texttimes\,32 array were connected to four synchronized Vantage 256 scanners, each providing 256 channels~\cite{mccall2023non, demeulenaere2022vivo}. This configuration enables simultaneous acquisition from all elements but increases system cost and complexity~\cite{demeulenaere2022vivo}. Sub-aperture multiplexing allows a single scanner to acquire data sequentially from the full array, reducing hardware requirements at the expense of volume rate~\cite{chavignon20213d, chabouh20253d}. Whereas 2D rat-brain ULM has used 1000~frames/s~\cite{heiles2022performance}, a single-scanner multiplexed system acquired 3D mouse-brain data at 250~volumes/s~\cite{chabouh20253d}.

At lower volume rates, conventional ULM trackers face greater ambiguity in linking detections between consecutive frames. These methods use nearest-neighbor matching or distance-based bipartite assignment, such as the Hungarian algorithm~\cite{heiles2022performance, song2018improved}. Larger inter-frame displacements make several detections plausible matches, weakening spatial proximity as an association criterion~\cite{dencks2023ultrasound, huang2023acceleration}. For example, Tuccio \emph{et al.} linked degraded vessel reconstruction at low frame rates to false pairing at crossings and junctions~\cite{tuccio2024time}, while Guo \emph{et al.} reported 47\% lower velocities at 100~Hz than at 1000~Hz in rat-brain data~\cite{guo2023frame}. To reduce these association errors, previous studies have incorporated Kalman filtering, which estimates each microbubble's motion from earlier detections and predicts its position in the next frame~\cite{huang2023acceleration, tang2020kalman}. However, these predictions depend on a reliable initial motion estimate and accurate subsequent tracking. An incorrect match can bias the motion estimate and later predictions, increasing the risk of further errors, especially when inter-frame displacements are large.

Multiple-hypothesis tracking (MHT) can alleviate this ambiguity by delaying association decisions until candidate trajectories have been evaluated over several frames~\cite{reid2003algorithm, blackman2004multiple}. When more than one detection could extend a trajectory at the next time step, MHT retains each possibility as a separate branch. It follows these alternatives over several time steps, evaluates their motion consistency, and then uses global optimization to select the most likely trajectories~\cite{kim2015multiple}. By postponing the final choice of matching detections, the tracker can use information from later frames to resolve earlier ambiguities, an approach also explored in ULM~\cite{solomon2019exploiting}. Inspired by this idea, our previous work developed a four-frame MHT method that enabled ULM at 48~Hz in a porcine model~\cite{zhang2022cerebral}. Our subsequent clinical study extended this approach to patients with traumatic brain injury, achieving robust bedside ULM at approximately 110~Hz~\cite{li2026clinically}. Together, these results support MHT as a practical approach to ULM at low frame rates.

Therefore, extending this capability to volumetric ULM could alleviate the tracking difficulties associated with reduced volume rates and ease the trade-off between imaging performance and system complexity. However, moving from 2D to 3D poses a substantial computational challenge. With fixed-size search neighborhoods, detecting microbubble candidates on a grid of $n$ samples per axis scales from $O(n^2)$ in 2D to $O(n^3)$ in 3D. For tracking, an unpruned MHT tree with up to $b$ candidate matches per step generates up to $b^{L-1}$ trajectories per starting detection over $L$ volumes~\cite{kim2015multiple}. For a four-volume window, this candidate count is cubic in $b$. Efficient localization and control of hypothesis growth are needed to make multi-volume tracking practical for 3D ULM.

To meet this need, we develop 3D-MHT, which extends our 2D tracker~\cite{li2026clinically, zhang2022cerebral} to volumetric ULM, and evaluate its tracking performance at reduced volume rates. The main contributions are as follows. First, a batched GPU pipeline enables efficient 3D microbubble localization by combining parallel fitting with screening based on fit quality and microbubble shape. Second, a track-management strategy limits hypothesis growth in dense 3D data by extending older tracks first and constructing new four-volume hypotheses only from detections left unassigned by active tracks.
Combining GPU localization with C++ tracking yielded a throughput of approximately 7800 volumes/s for in vivo data with about 100 detected microbubbles per volume. We compare 3D-MHT with two established tracking methods, Hungarian~\cite{chabouh20253d} and Kalman-filtered Hungarian~\cite{huang2023acceleration, bourquin2024quantitative}. The evaluation uses simulated vascular trees with known trajectories and a public in vivo mouse-brain dataset~\cite{chabouh20253d}, with the latter tested at its native volume rate and after twofold and fourfold downsampling. The results show that 3D-MHT achieves higher tracking accuracy in simulation and greater consistency across volume rates in vivo than both comparison methods.

\section{Methods}
\subsection{Overview}
\begin{figure*}[!t]
\centering
\includegraphics[width=\textwidth]{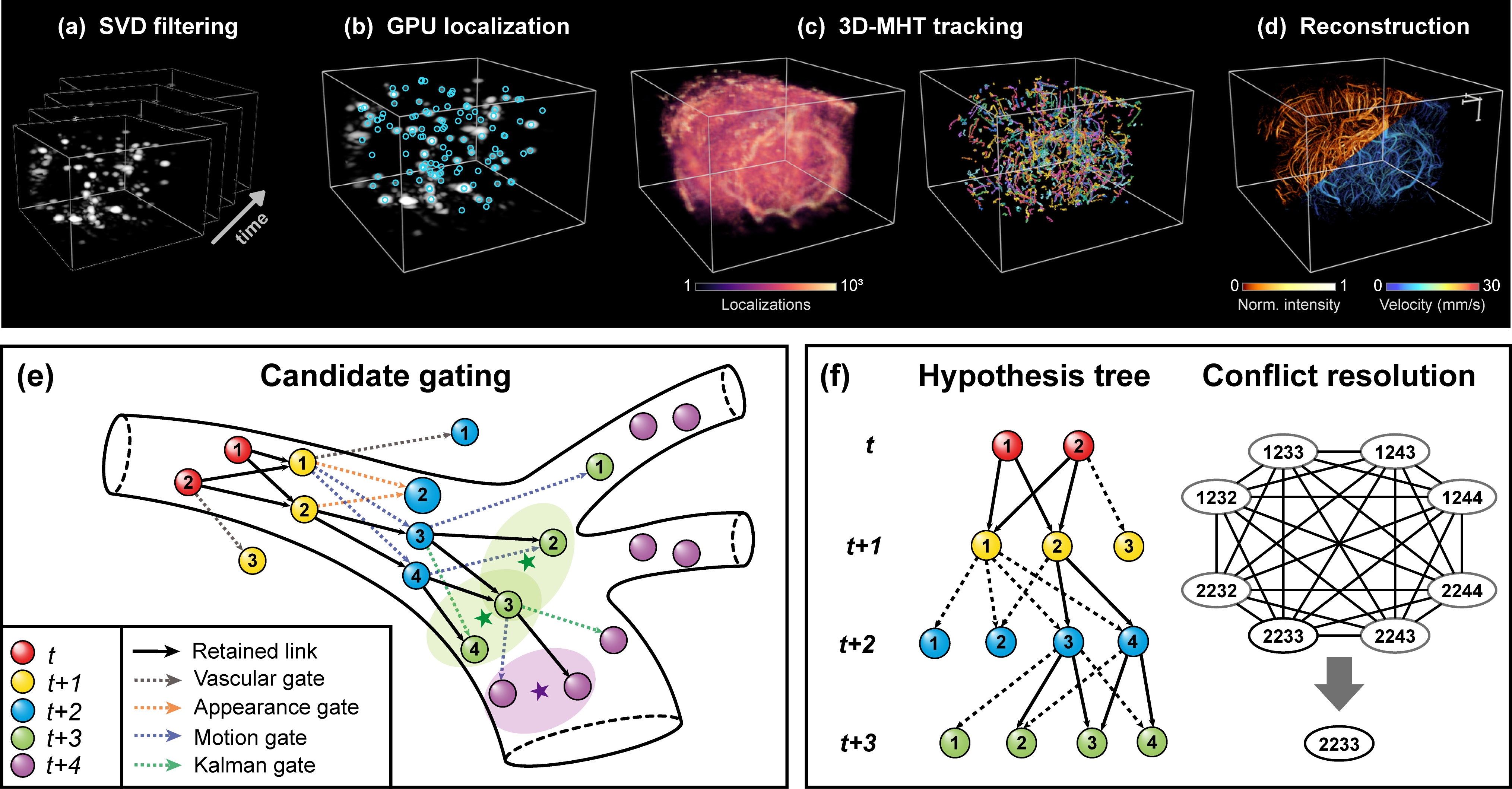}
\caption{3D-MHT processing pipeline. (a) SVD-filtered volumes. (b) GPU-based
microbubble localization, with localized microbubbles marked by cyan circles.
(c) 3D-MHT tracking. A vascular mask built from all localizations (left)
serves as a structural prior for microbubble tracking (right).
(d) Super-resolved density (upper left) and velocity (lower right) maps. Scale
bars (upper right of (d)), 1~mm along each axis. (e) Candidate gating. Stars indicate Kalman-predicted positions, and
shaded ellipses indicate validation gates. (f) Hypothesis generation over four
time steps (left) and conflict resolution (right). Dashed branches indicate
pruned hypotheses. Each vertex in the conflict graph represents a candidate
trajectory, labeled by the detection indices at the four time steps. Edges
connect trajectories that share a detection, and conflict resolution is
formulated as a maximum-weight independent set (MWIS) problem.}
\label{fig:workflow_overview}
\end{figure*}

The whole pipeline is illustrated in Fig.~\ref{fig:workflow_overview}. A
singular value decomposition (SVD) filter is first applied to the beamformed
in-phase/quadrature (IQ) data to remove tissue clutter~\cite{demene2015svd}
(Fig.~\ref{fig:workflow_overview}(a)). 3D-MHT then localizes microbubbles on
the GPU (Fig.~\ref{fig:workflow_overview}(b)) and links them into trajectories
(Fig.~\ref{fig:workflow_overview}(c)) to reconstruct super-resolved density and
velocity maps (Fig.~\ref{fig:workflow_overview}(d)). The localization procedure
and the tracking steps illustrated in Fig.~\ref{fig:workflow_overview}(e) and
(f) are detailed below.

\subsection{3D Microbubble Localization}
\label{sec:loc}
The localization stage of 3D-MHT estimates the position, size, and intensity of
each microbubble in every volume, providing the quantities needed for
subsequent tracking. To handle the computational demands of 3D
localization~\cite{heiles2019ultrafast, zhang2026fast}, a GPU-based pipeline
performs three steps: candidate detection, sub-voxel fitting, and quality
screening (Fig.~\ref{fig:workflow_overview}(b)).

Candidate detection selects voxels that are local maxima within their
3\,\texttimes\,3\,\texttimes\,3 neighborhood and exceed a normalized intensity
threshold of 0.1. Sub-voxel fitting then refines each candidate by fitting the
axis-aligned anisotropic 3D Gaussian with a constant background
\begin{equation}
g(\mathbf{r})=A\exp\!\Big[-\!\!\sum_{u\in\{z,x,y\}}\!\frac{(r_u-\mu_u)^2}{2\sigma_u^2}\Big]+b
\label{eq:psf_model}
\end{equation}
to the 7\,\texttimes\,7\,\texttimes\,7-voxel region of interest (ROI) centered on it. The eight
parameters of~\eqref{eq:psf_model}, namely the amplitude $A$, the center
$\boldsymbol{\mu}$, the widths $\boldsymbol{\sigma}$, and the background $b$, are estimated by
nonlinear least squares with a Levenberg--Marquardt
solver with adaptive damping and at most 30
iterations~\cite{levenberg1944method, marquardt1963algorithm}. The fitted center, the
volume of the fitted half-maximum ellipsoid, and the fitted amplitude give the
position, size, and intensity of each detection.

Quality screening then removes false detections. A fit is kept only if its
amplitude exceeds the root-mean-square residual by at least 3~dB and its
coefficient of determination $R^2$ is at least 0.45. Its half-maximum
ellipsoid must also have semi-axes between 0.6 and 3.5~voxels and an aspect ratio
of at most 3, which excludes likely merged bubbles.

To localize long volumetric sequences efficiently, we pool the candidates of
many volumes and process them together on the GPU. The volumes are loaded onto
the GPU in blocks sized to its free memory. In each block, candidate detection
checks in parallel whether each voxel is a local maximum above the intensity
threshold. The candidates from all volumes in the block are then pooled by
copying their 7\,\texttimes\,7\,\texttimes\,7-voxel ROIs into one array. Each
GPU thread fits and screens one candidate from this array. Intermediate results
stay on the GPU, and only the kept detections are copied back to the host. The
detections kept at time step $t$ form the set $\mathcal{I}_t$, the input to
tracking.

\subsection{3D Multiple-Hypothesis Tracking}
\label{sec:mht}
In this work, 3D-MHT links microbubble detections by constructing and
evaluating trajectory hypotheses over four consecutive time steps. The tracking
stage involves four steps: hypothesis generation, candidate gating,
Kalman-based scoring, and conflict resolution
(Fig.~\ref{fig:workflow_overview}(e) and (f)).

\subsubsection{Hypothesis Generation}
This step builds potential trajectories from the detections that no track has
taken. To limit the number of trajectory hypotheses, the algorithm searches the
next volume for the $n_{\mathrm{near}}$ detections nearest to the last
detection of each candidate trajectory. Starting from such a detection
$i\in\mathcal{I}_t$, the branches reach untaken detections
$j\in\mathcal{I}_{t+1}$, then $k\in\mathcal{I}_{t+2}$, and then
$l\in\mathcal{I}_{t+3}$. Each resulting chain forms a trajectory hypothesis
$\tau=(i,j,k,l)$ (Fig.~\ref{fig:workflow_overview}(f), left). With
$n_{\mathrm{near}}=5$ (Table~\ref{tab:mht_parameters}), each starting detection
yields at most $5^3=125$ hypotheses.

\subsubsection{Candidate Gating}
\begin{subequations}\label{eq:pruning_gates}
Even with nearest-neighbor branching, most hypotheses are physically
implausible, and scoring all of them would be costly. Candidate gating removes
these hypotheses with loose thresholds and leaves the final choice to conflict
resolution. A hypothesis is kept only if both of its triplets, $(i,j,k)$ and
$(j,k,l)$, pass the motion, appearance, and vascular gates below
(Fig.~\ref{fig:workflow_overview}(e)).

The motion gate requires a microbubble to move smoothly over a few time steps.
For a triplet $(a,b,c)$, let $\mathbf{p}_a=(z,x,y)$ denote the position of
detection $a$ along the depth, lateral, and elevation axes, and similarly for
detections $b$ and $c$. The displacements
$\Delta\mathbf{p}_1=\mathbf{p}_b-\mathbf{p}_a$ and
$\Delta\mathbf{p}_2=\mathbf{p}_c-\mathbf{p}_b$ have lengths $d_1$ and $d_2$. The
gate bounds the step length, the turning angle, and the change in step length:
\begin{align}
d_1,\,d_2&\le r_{\max},\label{eq:gate_motion}\\
\frac{\Delta\mathbf{p}_1\!\cdot\!\Delta\mathbf{p}_2}{d_1d_2}&\ge\cos\theta_{\mathrm{th}},\label{eq:gate_angle}\\
\frac{|d_1-d_2|}{\max(d_1,d_2)}&\le\eta,\label{eq:gate_step}
\end{align}
where $r_{\max}$ is the distance a microbubble travels in one time step at the
prescribed maximum speed $v_{\max}$. The angle and step-length conditions are
skipped when both displacements are shorter than the prescribed threshold
$d_{\mathrm{small}}$.

The appearance gate limits relative changes in fitted size and intensity
between linked detections, since a microbubble is expected to produce similar
echoes over a few time steps. For each link $(a,b)$ of the triplet it requires
\begin{align}
\frac{|\Omega_a-\Omega_b|}{\max(\Omega_a,\Omega_b)}&\le T_\Omega,\label{eq:gate_appearance}\\
\frac{|I_a-I_b|}{\max(I_a,I_b)}&\le T_I,\label{eq:gate_intensity}
\end{align}
where $\Omega_a$ is the volume of the fitted half-maximum ellipsoid of detection
$a$ and $I_a$ is its fitted amplitude.

The vascular gate rejects links that leave the vessels, such as jumps to a
neighboring branch or to a false positive outside a vessel. It uses the vascular
mask (Fig.~\ref{fig:workflow_overview}(c)), a binary map of the voxels that
contain at least one localization. For a link $(a,b)$ of length
$d_{ab}=\lVert\mathbf{p}_b-\mathbf{p}_a\rVert$, the overlap $o_{ab}$ is the
fraction of points sampled along the segment that fall inside the mask, and the
link is kept only if $o_{ab}>\rho(d_{ab})$, with
\begin{equation}
\rho(d)=\begin{cases}
0.25, & d<d_{\mathrm{small}},\\
0.50, & d_{\mathrm{small}}\le d\le r_{\max}/2,\\
0.90, & d>r_{\max}/2.
\end{cases}
\label{eq:gate_vascular}
\end{equation}
Larger inter-volume displacements, caused by either faster flow or lower volume
rates, increase the risk of incorrect associations. Therefore, longer links
require greater overlap with the vascular mask to favor connections that follow
the vessel paths. The gating parameters $v_{\max}$, $\theta_{\mathrm{th}}$,
$\eta$, $d_{\mathrm{small}}$, $T_\Omega$, and $T_I$ were set empirically, with
their values listed in Table~\ref{tab:mht_parameters}.
\end{subequations}

\subsubsection{Kalman-Based Hypothesis Scoring}
Conflict resolution needs a continuous score of how smoothly each hypothesis
moves, which the binary gates do not provide. We adapt the motion score of Kim
\emph{et al.}~\cite{kim2015multiple} and compute it using a Kalman filter with
a constant-acceleration motion
model~\cite{huang2023acceleration, tang2020kalman, kalman1960new, yan2022super, taghavi2022ultrasound, lok2022three}.
After initialization from the first detection, the filter predicts a position
$\hat{\mathbf{p}}$ for each subsequent detection at position $\mathbf{p}$. The
covariance matrix $S$ of the residual $\mathbf{p}-\hat{\mathbf{p}}$ accounts
for both prediction uncertainty and measurement noise. The detection is scored
by
\begin{align}
d_M&=\sqrt{(\mathbf{p}-\hat{\mathbf{p}})^{\top}S^{-1}(\mathbf{p}-\hat{\mathbf{p}})},\label{eq:mahalanobis}\\
\lambda&=\log V-\tfrac{1}{2}\log\lvert 2\pi S\rvert-\tfrac{1}{2}d_M^2,\label{eq:kalman_score}
\end{align}
where $V$ is the imaged volume and $\lvert\cdot\rvert$ denotes the determinant.
The score $L_\tau$ of a hypothesis is the sum of $\lambda$ over all scored
detections of its track.

The Kalman gate, the fourth gate in Fig.~\ref{fig:workflow_overview}(e), rejects
a hypothesis if a scored detection has $d_M>\gamma$ or $\lambda<p_{\min}$. For a
correct detection with Gaussian errors, $d_M^2$ follows a chi-square
distribution with three degrees of freedom, and
$\gamma=\sqrt{\chi^2_{3,0.99}}$ keeps 99\% of correct detections. The value
$p_{\min}=-5$ was set empirically.

\subsubsection{Conflict Resolution}
After gating and scoring, different hypotheses may still share a detection, but
each detection can be assigned to at most one trajectory. We treat the
hypotheses as vertices of a conflict graph and join two hypotheses by an edge if
they share a detection (Fig.~\ref{fig:workflow_overview}(f), right). Each
hypothesis $\tau$ is given the positive weight $w_\tau=\exp(L_\tau)$.
Hypotheses linked by conflicts, directly or through other hypotheses, form a
cluster, and each cluster is resolved separately to reduce computational cost.
Within each cluster, the selection is formulated as a maximum-weight
independent set (MWIS) problem. It seeks the set of hypotheses with the largest
total weight in which no two are joined by an edge. Because finding an exact
MWIS is NP-hard~\cite{karp1972reducibility}, we solve it approximately with a
greedy heuristic adapted from the algorithm proposed by
Olmi~\cite{olmi2010findmis}. This procedure enables global optimization of
microbubble assignments over four volumes.

\subsubsection{Track Management}
\label{sec:track_ext}
At each time step, existing tracks are extended in order of their starting
times, earliest first, before new tracks are initialized. For each existing
track, the candidates are the $n_{\mathrm{near}}$ detections in the next volume
that are nearest to its last detection (purple detections in
Fig.~\ref{fig:workflow_overview}(e)). Candidates already assigned to older
tracks at this time step are then excluded.
Each remaining candidate is combined with the last three detections of the track to form
a four-step hypothesis, which undergoes candidate gating, Kalman-based scoring,
and conflict resolution. The selected detection is appended to the track and
used to update its Kalman filter. If no candidate is selected, the track
terminates immediately without bridging missing volumes.

Once all existing tracks have been processed, new trajectory hypotheses are
generated from unassigned detections across four consecutive volumes. These
hypotheses undergo candidate gating, Kalman-based scoring, and conflict
resolution separately from those used for track extension. Each hypothesis retained after optimization
initializes a new track, which follows the same extension and update procedure
at subsequent time steps. Finally, tracks shorter than $N_{\min}$ volumes
(Table~\ref{tab:mht_parameters}) are excluded from map reconstruction. The
remaining tracks are fitted with smoothing cubic B-splines along each axis.
The fitted tracks are then accumulated into density and velocity maps, with
velocities taken from the derivatives of the fitted curves.

To track long volumetric sequences efficiently, the C++ tracker keeps the work
at each time step small. Before tracking begins, the $n_{\mathrm{near}}$
nearest neighbors of each detection in the next volume are found with a k-d
tree, and the Kalman gains and score constants are tabulated for each track
length. During tracking, only the current hypotheses are stored, each with its
last three detections, Kalman state, and score. Tracks with different starting
times are handled separately, and hypotheses without shared detections are
accepted at once. The other hypotheses are grouped by shared detections and
passed to the MWIS solver. All working arrays are reused at every time step
instead of being created or copied again.

\section{Experimental Setup}
\label{sec:exp}

\subsection{Simulation Dataset}
\label{subsec:sim_dataset}
\begin{figure}[!t]
\centering
\includegraphics[width=\columnwidth]{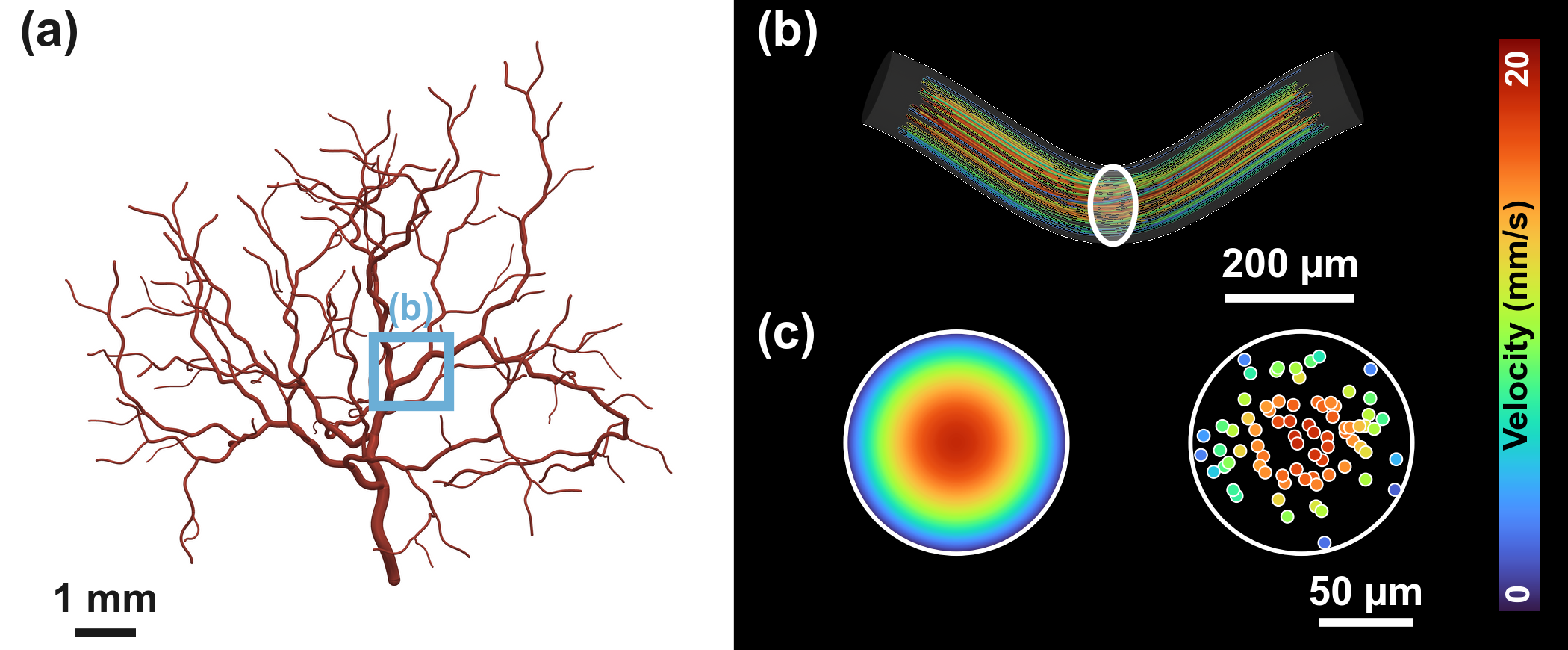}
\caption{Simulation geometry and flow model. (a) One of the eight vascular
trees (201 segments, diameters 20--200~\textmu m). The box marks the segment in
(b). (b) Trajectories, colored by speed, of all microbubbles that crossed the
cross-section (ellipse) of a 120-\textmu m segment in 4~s. (c) Poiseuille
velocity profile of this segment (left) and centers of these microbubbles at
the cross-section (right).}
\label{fig:simulation_vascular_trees}
\end{figure}

To evaluate tracking accuracy, we simulated microbubble flow in eight 3D
vascular trees within a 10\,\texttimes\,10\,\texttimes\,10~mm\textsuperscript{3} volume
(Fig.~\ref{fig:simulation_vascular_trees}(a)). The trees were generated by an
automated SimVascular workflow~\cite{updegrove2017simvascular} that grows
random, curved branching networks from a single inlet. Each tree consists of
201 unbranched vessel segments joined at branch points, with diameters from 20 to 200~\textmu m, the range of vessel diameters imaged by 3D ULM in the mouse
brain~\cite{demeulenaere2022vivo}. For each geometry, the flow-rate distribution across the
vascular network was obtained from a reduced-order one-dimensional (1D)
hemodynamic
simulation~\cite{formaggia2003onedimensional,sherwin2003onedimensional,pfaller2022automated},
assuming steady flow, rigid vessel walls, and a Newtonian fluid. The inlet
flow was set so that the maximum centerline speed in the tree was
30~mm/s, close to the highest flow speed of 28.4~mm/s
measured by 3D ULM in the rat brain~\cite{chavignon20213d}.

Microbubbles were initially distributed uniformly within the vessel lumen and
propagated through the branching network according to the prescribed flow
field. Within a segment of radius $R$ and flow rate $Q$, each bubble moved
parallel to the vessel axis at its radial position $r$ with the Poiseuille
speed $v(r)=2Q(\pi R^2)^{-1}[1-(r/R)^2]$
(Fig.~\ref{fig:simulation_vascular_trees}(b), (c)). Each simulation covered
4~s at 250~Hz (1000 volumes), providing ground-truth microbubble trajectories.

To assess tracking performance at different densities, microbubble
concentrations were set to 25, 50, and 100~bubbles/cm\textsuperscript{3}. The
upper value was chosen to approximate the estimated 96\,\textpm\,4 spatially
resolvable bubbles in the 1-cm\textsuperscript{3} imaging volume, based on the
point-spread function (PSF) of the in vivo imaging
setup~\cite{christensenjeffries2019poisson, belgharbi2023anatomically}.

Because this study focuses on tracking at different volume rates, the
simulation skipped the localization stage and generated detections directly
from the true positions of all bubbles.
Each detection was offset from its true position by isotropic 3D Gaussian noise
with a mean error of $\lambda/10$ (20~\textmu m, $\lambda=197$~\textmu m at
7.8~MHz), the order of the localization precision measured in
vivo~\cite{hingot2021measuring}. In real data, background noise causes false
localizations in single volumes~\cite{song2018improved}. False positives were
therefore added at random positions and accounted for 20\% of all
detections~\cite{taghavi2022ultrasound,shin2024context}.

All localization errors and false positives were generated once on the
250-Hz stream. The 125- and 62.5-Hz inputs were obtained by uniform temporal
downsampling. The vascular mask of each rate was built from the detections at
that rate.

\subsection{In Vivo Dataset}
\label{sec:invivo}
To evaluate the trackers on real data, we used the publicly available 3D
transcranial ULM dataset of the awake mouse brain~\cite{chabouh20253d}, acquired
with a 1024-element 7.8-MHz matrix array on a Verasonics scanner at a native
volume rate of 250~Hz. All 400 acquisition blocks were used (80\,000
volumes, 320~s). Microbubbles were localized once at 250~Hz, and
125- and 62.5-Hz inputs were obtained by keeping every second and every
fourth volume, with a vascular mask built from each input sequence. Because
ground-truth trajectories are unavailable in vivo, each tracker's 250-Hz
reconstruction served as its own reference. The present study reused existing
data and involved no new animal procedures.

\subsection{Compared Trackers}
\label{sec:methods}
To evaluate 3D-MHT at reduced volume rates, we compared it with two
established methods: Hungarian and Kalman-filtered Hungarian (KF+Hungarian)
tracking. Hungarian tracking used the open-source PeasyTracker of
Open-3DULM~\cite{chabouh20253d}. KF+Hungarian extended the
constant-acceleration Kalman tracker~\cite{huang2023acceleration} to 3D. It
predicts the position of each track in the next volume and assigns detections
by how well they match these predictions~\cite{bourquin2024quantitative}. All
trackers received the same detections, with their common parameters set to
the same values (Table~\ref{tab:mht_parameters}).

\begin{table}[!h]
\centering
\mixedcasetablecaption{Tracking parameters for the simulation and in vivo
experiments}
\label{tab:mht_parameters}
\scriptsize
\setlength{\tabcolsep}{3.0pt}
\renewcommand{\arraystretch}{1.04}
\begin{tabular}{@{}>{\raggedright\arraybackslash}p{0.50\columnwidth}
*{2}{>{\centering\arraybackslash}p{0.22\columnwidth}}@{}}
\toprule
\multicolumn{1}{c}{Parameter} & Simulation & In vivo \\
\midrule
Hypothesis window / $n_{\mathrm{near}}$ & 4 volumes / 5 & 4 volumes / 5 \\
Direction threshold $\theta_{\mathrm{th}}$ & 60\textdegree & 60\textdegree \\
Relative-displacement threshold $\eta$ & 50\% & 50\% \\
Small-displacement threshold $d_{\mathrm{small}}$ & 1 voxel & 1 voxel \\
Vascular-overlap threshold $\rho(d)$ & 90\%/50\%/25\% & 90\%/50\%/25\% \\
Appearance threshold ($T_\Omega$ / $T_I$) & 75\% / 75\% & 75\% / 75\% \\
Kalman noise $\sigma_m$ / $\sigma_a$ & 10~\textmu m / 400~mm/s\textsuperscript{2} & 15~\textmu m / 300~mm/s\textsuperscript{2} \\
Maximum speed $v_{\max}$ & 30 mm/s & 30 mm/s \\
Minimum track length $N_{\min}$ (volumes) & 10/5/3 & 10/5/3 \\
Volume rate (Hz) & 250/125/62.5 & 250/125/62.5 \\
\bottomrule
\end{tabular}
\end{table}

\subsection{Evaluation Metrics}
\label{sec:metrics}
In simulation, where the true trajectory of every microbubble is known, we
evaluated track purity and the accuracy of velocity estimates. In vivo, where
no ground truth exists, we assessed the consistency of each tracker's
reconstructions across different volume rates.

\subsubsection{Simulation Metrics}
For each reconstructed track, the true microbubble contributing the most
detections is defined as the reference microbubble. After excluding false
positives, track purity is the percentage of detections in the track belonging
to its reference microbubble. Mean track purity is calculated over tracks
containing at least one true detection.

For each track, velocity estimates are compared with those of its reference
microbubble at the same time points. Reference velocities are obtained from the
true trajectory. For $N$ samples, the association-aware speed and vector
root-mean-square errors (RMSEs) are:
\begin{align}
\mathrm{RMSE}_{\lvert v\rvert}
&=\sqrt{\frac{1}{N}\sum_{n=1}^{N}
\left(\lVert\widehat{\mathbf{v}}_n\rVert-
\lVert\mathbf{v}^{*}_n\rVert\right)^2},\label{eq:aa_velocity_rmse}\\
\mathrm{RMSE}_{\mathrm{vec}}
&=\sqrt{\frac{1}{N}\sum_{n=1}^{N}
\left\lVert\widehat{\mathbf{v}}_n-
\mathbf{v}^{*}_n\right\rVert^2},\label{eq:aa_vector_rmse}
\end{align}
where $\widehat{\mathbf{v}}_n$ and $\mathbf{v}^{*}_n$ are the $n$th estimated
and reference velocity samples. All simulation metrics were computed for each
vascular tree and reported as mean $\pm$ SD over the eight vascular trees for
each condition. 3D-MHT was compared with each of the other two methods by
two-sided paired t-tests across the vascular trees, with Holm correction over
all 54 comparisons (nine conditions, three metrics, and two methods), and
$P < 0.05$ was considered significant.

\subsubsection{In Vivo Metrics}
In vivo, ground-truth trajectories and velocities are unavailable, preventing
direct evaluation of track purity and velocity errors. We therefore evaluated
cross-rate self-consistency, defined as the agreement between each tracker's
reconstructions at 125 and 62.5~Hz and its own 250-Hz reconstruction. Because
all inputs were derived from the same acquisition, robust tracking should yield
consistent vascular and velocity maps across volume rates.

Two measures compare the reconstructions. The relative mean-speed difference is
the absolute difference between the mean speeds of the reduced-rate and
250-Hz velocity maps, divided by the 250-Hz mean speed. The exact-voxel Dice
coefficient measures the voxel-wise overlap of the vessels reconstructed at the
two rates.

Moreover, we checked each link against the tracker's own 250-Hz tracks and
reported the percentage of reproduced links, defined as links whose two
detections belong to the same 250-Hz track.

Spatial resolution at different volume rates was evaluated using Fourier shell
correlation (FSC) with the 2$\sigma$ threshold
criterion~\cite{hingot2021measuring}.

\subsection{Implementation Details}
\label{sec:implementation_details}
All processing ran on one workstation (Intel Xeon w9-3495X, NVIDIA RTX 6000 Ada
Generation GPU, Ubuntu 24.04.3 LTS). Localization was implemented in C++ with
CUDA kernels, 3D-MHT was implemented in C++ and timed on a single CPU core,
and the other two trackers ran in Python.

\section{Results}
\label{sec:results}

\subsection{Simulation Data}
\label{sec:results_simulation}
\begin{figure}[!t]
\centering
\includegraphics[width=\columnwidth]{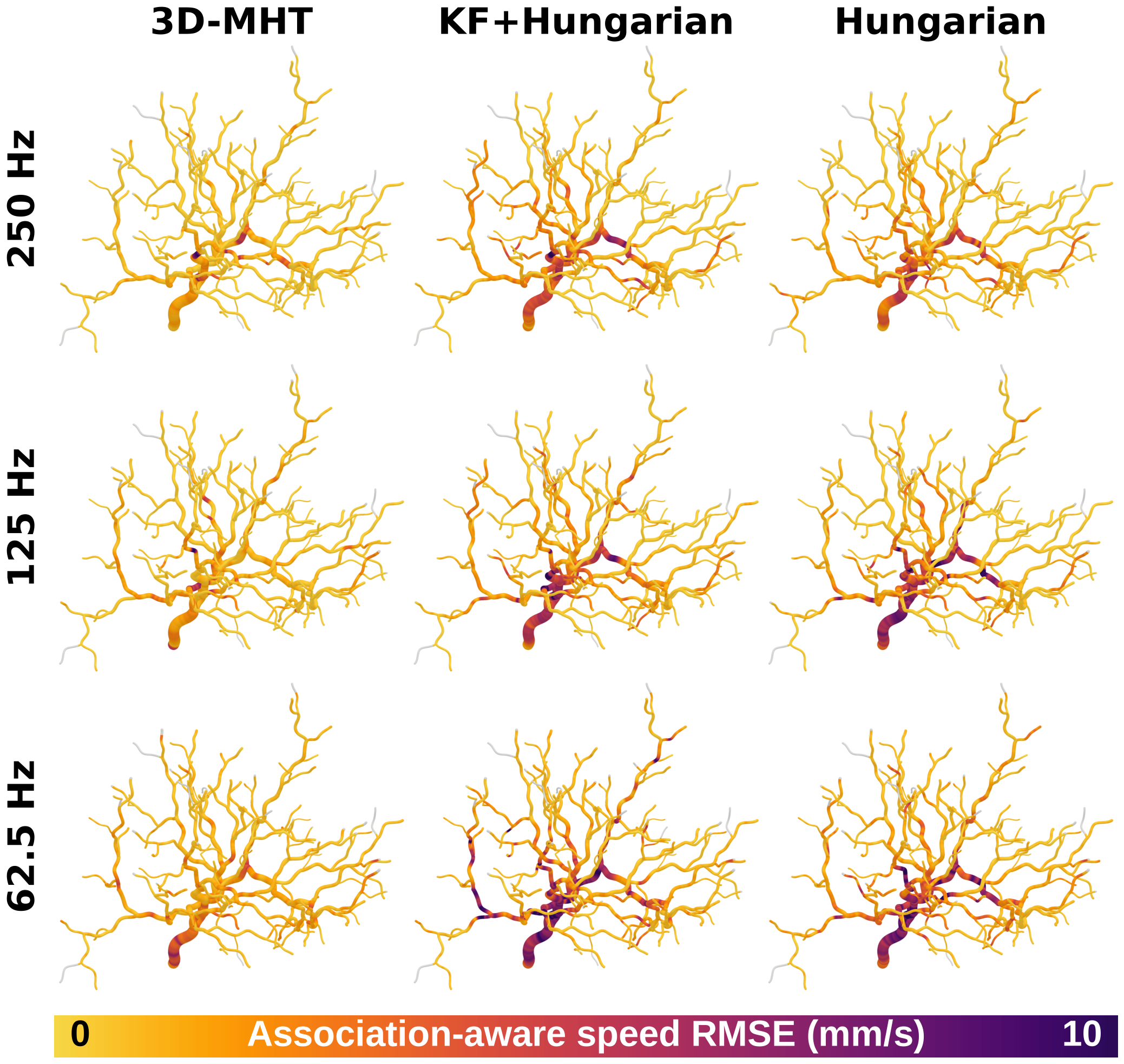}
\caption{Association-aware speed RMSE on a sample vascular tree at
100 bubbles/cm\textsuperscript{3}. Rows show volume rates, and columns show
methods.}
\label{fig:simulation_speed_error}
\end{figure}

To show where tracking errors arise as the volume rate decreases, we mapped
the association-aware speed RMSE of the three methods on a sample vascular
tree at the highest concentration (100 bubbles/cm\textsuperscript{3},
Fig.~\ref{fig:simulation_speed_error}). At 250~Hz, KF+Hungarian and
Hungarian already showed higher errors along the trunk near the inlet and its
proximal branches. As the volume rate decreased to 125 and 62.5~Hz, these
errors increased and spread to more branches. In contrast, the error of 3D-MHT
remained low along most of the tree at 250 and 125~Hz and increased mainly
along the trunk at 62.5~Hz.

\begin{figure}[!t]
\centering
\includegraphics[width=\columnwidth]{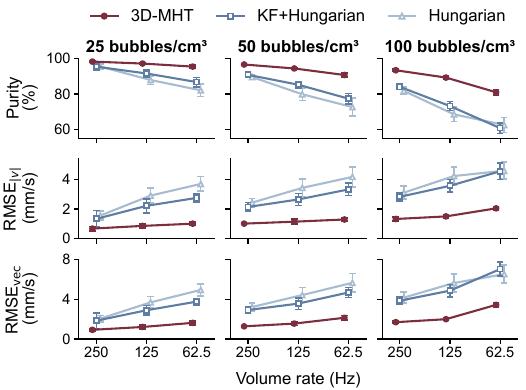}
\caption{Tracking accuracy in simulation. Rows show purity
and the association-aware speed and vector RMSEs, and columns show the three
concentrations. Markers show the mean over eight trees, and error
bars show the SD. All
differences between 3D-MHT and each other method were significant (paired
t-test across trees, Holm-corrected \mbox{\unboldmath$P \le 0.013$}).}
\label{fig:simulation_accuracy}
\end{figure}

Averaged over all eight trees (Fig.~\ref{fig:simulation_accuracy}),
lowering the volume rate or raising the concentration reduced the purity and
increased the speed and vector RMSE of all three methods. 3D-MHT achieved the
highest purity and the lowest speed and vector RMSE for all nine tested
conditions, and all differences from the other two methods were significant
(paired t-test, Holm-corrected $P \le 0.013$).
3D-MHT also had the smallest SD across trees for every condition and metric.

When the volume rate was reduced from 250~Hz to 125 and 62.5~Hz, 3D-MHT
showed the smallest decrease in purity and the smallest increase in speed and
vector RMSE at every concentration. At the highest concentration and
62.5~Hz, the absolute decrease in purity was 12.4\% for 3D-MHT, compared
with 23.3\% and 19.2\% for KF+Hungarian and Hungarian, respectively. The speed
RMSE of 3D-MHT rose by 0.72~mm/s, compared with 1.73 and 1.49~mm/s. Overall,
the margin of 3D-MHT over the second-best method in each condition grew as the
volume rate decreased. This margin also grew as the concentration increased.
Even at 250~Hz, the speed RMSE of KF+Hungarian, the second-best method, was
about twice that of 3D-MHT, consistent with the higher trunk errors in
Fig.~\ref{fig:simulation_speed_error}.

\begingroup
\color{subsectioncolor}
\subsection{In Vivo Data}
\label{sec:results_fullfield}
\endgroup
\restoreafterheading
\subsubsection{Density and Velocity Maps}
\begin{figure*}[!t]
\centering
\includegraphics[width=0.98\textwidth]{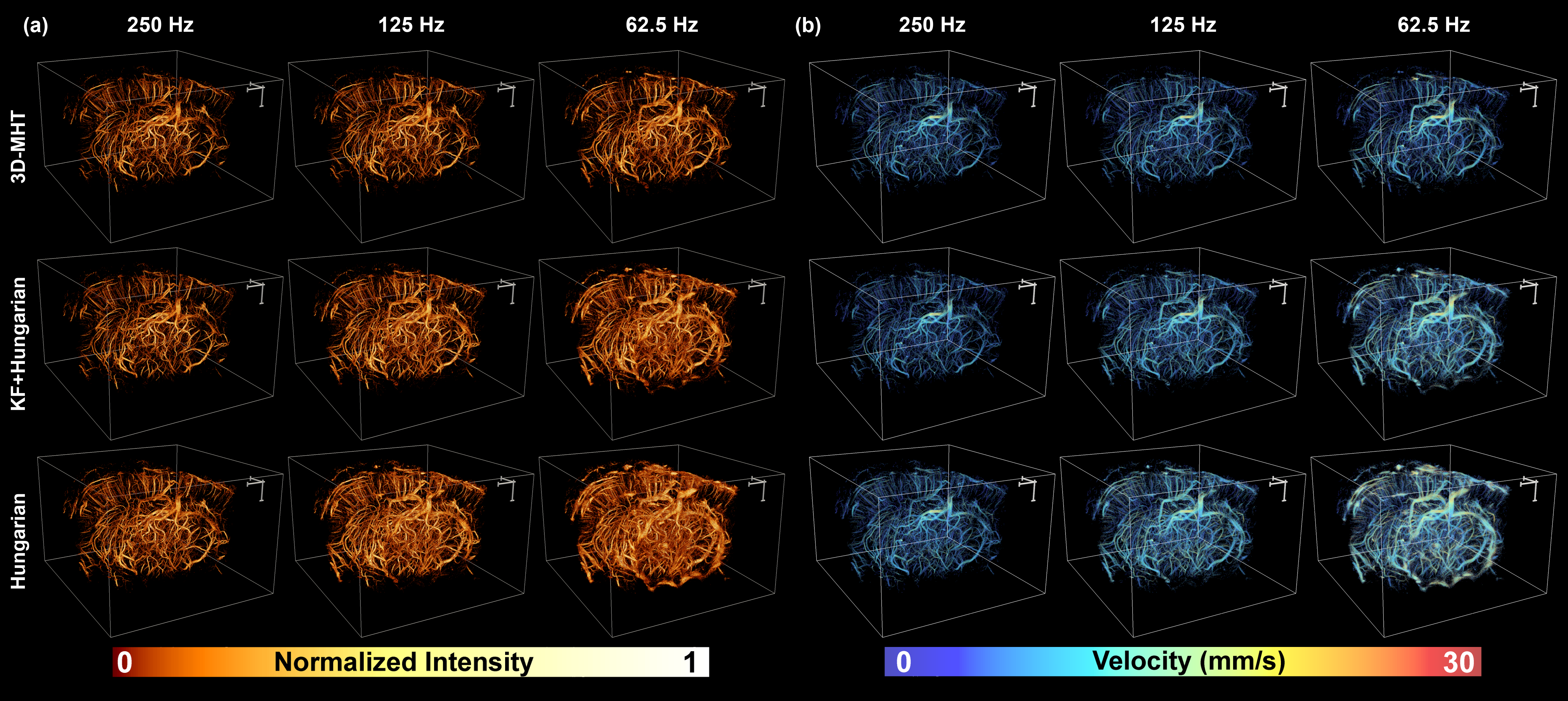}
\caption{Full-field 3D reconstructions at 250, 125, and 62.5~Hz.
(a) Normalized density and (b) velocity maps. Scale bars, 1~mm.}
\label{fig:global_tracking}
\end{figure*}
To test whether these trends hold in real data,
Fig.~\ref{fig:global_tracking} compares the reconstructions of each method at
250, 125, and 62.5~Hz.
\begin{figure}[!t]
\centering
\includegraphics[width=\columnwidth]{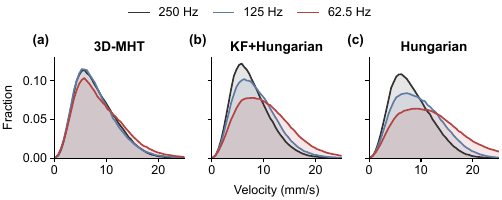}
\caption{In vivo velocity distributions across volume rates.
(a)--(c) Velocity distribution of the vessel voxels in the velocity map of each
method at 250, 125, and 62.5~Hz.}
\label{fig:invivo_speed_dist}
\end{figure}
At 250~Hz, the three density maps showed similar
major vessels and branching patterns. At 125~Hz, the 3D-MHT density map
closely resembled its 250-Hz map throughout the field of view, and at
62.5~Hz it changed less than the maps of the other two methods
(Fig.~\ref{fig:global_tracking}(a)). In contrast, the KF+Hungarian and
Hungarian density maps showed wider vessels and more filled-in signal as the
volume rate decreased, most visibly at 62.5~Hz. Since all density maps share
the same display scale and the reduced-rate inputs contain only one-half or
one-quarter of the 250-Hz detections, the extra signal cannot be attributed to
an increased detection count. It more likely reflects erroneous associations,
consistent with the larger purity loss of these two methods in simulation.

The differences among the three methods were more evident in the velocity maps
(Fig.~\ref{fig:global_tracking}(b)). At 125~Hz, the 3D-MHT velocity map kept
the spatial distribution and speed range of its 250-Hz map. In
contrast, the KF+Hungarian and Hungarian velocity maps showed higher speeds
over wider regions as the volume rate decreased, particularly along the large
vessels. This increase was already visible for Hungarian at 125~Hz and
became pronounced for both methods at 62.5~Hz.
Accordingly, the velocity distributions of these two methods broadened and
shifted toward higher speeds as the volume rate decreased
(Fig.~\ref{fig:invivo_speed_dist}). By comparison, the distribution of 3D-MHT
nearly overlapped its 250-Hz distribution at 125~Hz and shifted less at
62.5~Hz. Such a speed increase is
consistent with erroneous associations, which span longer distances at lower
volume rates and thus inflate the estimated speed.

\subsubsection{Consistency Between Volume Rates}
\label{sec:results_roi}
\begin{table}[!b]
\centering
\mixedcasetablecaption{In vivo cross-rate self-consistency
(KF+H: KF+Hungarian, Hung.: Hungarian)}
\label{tab:invivo_cross_rate}
\scriptsize
\setlength{\tabcolsep}{2pt}
\renewcommand{\arraystretch}{1.06}
\begin{tabular*}{\columnwidth}{@{\extracolsep{\fill}}llccc@{}}
\toprule
Rate & Method &
\shortstack{Relative mean-speed\\difference (\%) $\downarrow$} &
\shortstack{Exact-voxel\\Dice (\%) $\uparrow$} &
\shortstack{Reproduced\\links (\%) $\uparrow$} \\
\midrule
\multirow{3}{*}{125~Hz} & 3D-MHT & \textbf{0.74} & \textbf{68.59} & \textbf{90.39} \\
 & KF+H & 10.85 & 62.64 & 80.91 \\
 & Hung. & 16.15 & 61.09 & 82.63 \\
\midrule
\multirow{3}{*}{62.5~Hz} & 3D-MHT & \textbf{9.36} & \textbf{53.75} & \textbf{74.08} \\
 & KF+H & 34.78 & 43.42 & 60.03 \\
 & Hung. & 47.46 & 41.01 & 60.42 \\
\bottomrule
\end{tabular*}
\end{table}
To quantify the consistency of the density and velocity maps across volume
rates, each method's reduced-rate reconstructions were compared with its 250-Hz
reference (Table~\ref{tab:invivo_cross_rate}). At both reduced rates, 3D-MHT
had the smallest relative mean-speed difference and the highest Dice
coefficient. At 62.5~Hz, its mean speed changed by 9.36\%, compared with
34.78\% and 47.46\% for KF+Hungarian and Hungarian.

\begin{figure}[!t]
\centering
\includegraphics[width=\columnwidth]{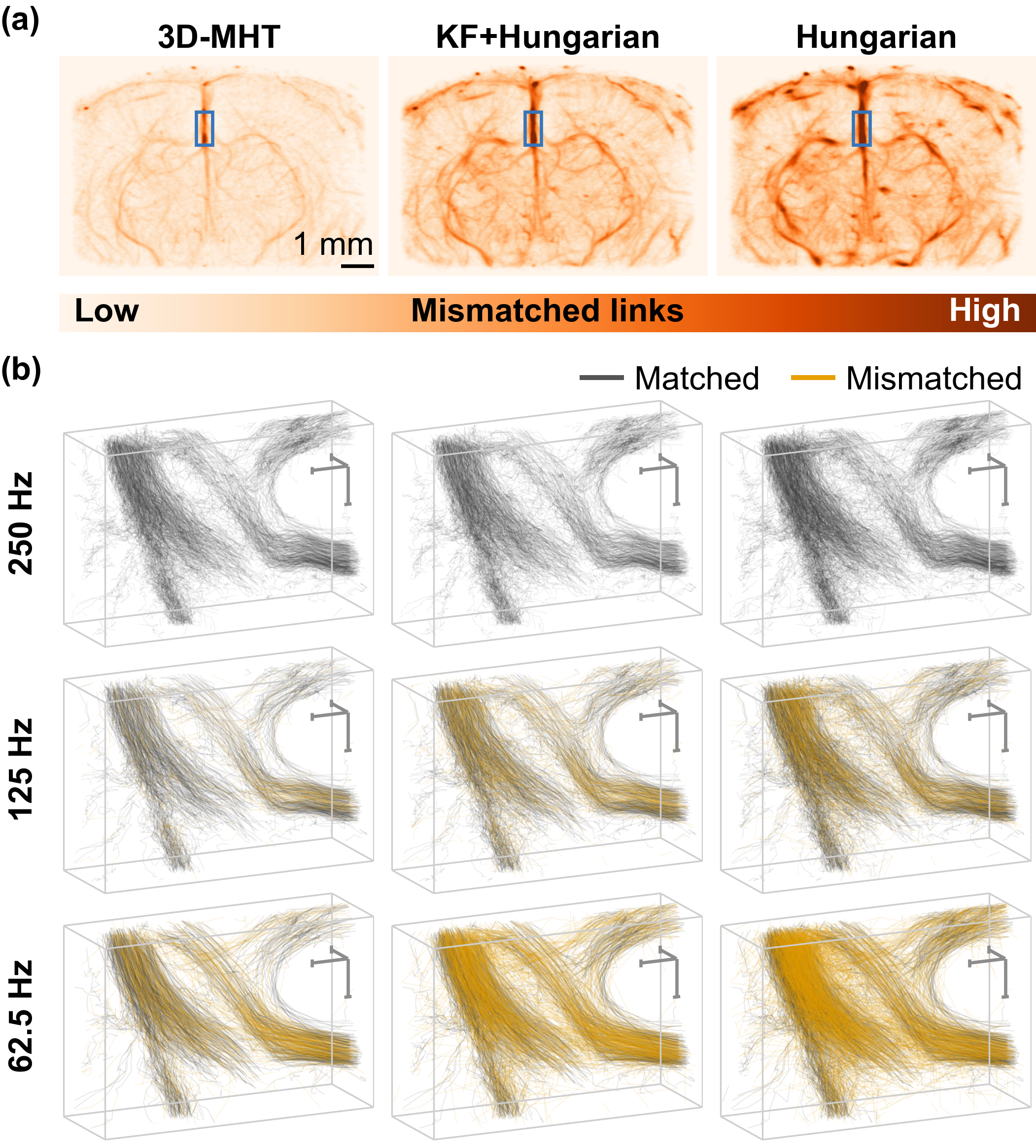}
\caption{Links at reduced volume rates checked against each tracker's own
250-Hz tracks. (a) Mismatched links at 62.5~Hz over the whole brain. The box marks (b). (b) Links in the
box at 250~Hz (top), 125~Hz (middle), and 62.5~Hz (bottom). Gray links are matched, and
orange links are mismatched.
Scale bars, 1~mm in (a) and 0.2~mm in (b).}
\label{fig:roi_tracking}
\end{figure}
Moreover, microbubble links at reduced volume rates were compared with each
method's own 250-Hz tracks (Fig.~\ref{fig:roi_tracking}). 3D-MHT reproduced
90.39\% and 74.08\% of its links at 125 and 62.5~Hz, whereas the other two
methods reproduced at most 82.63\% and 60.42\%
(Table~\ref{tab:invivo_cross_rate}). For KF+Hungarian and Hungarian, the
mismatched links were concentrated along the large vessels
(Fig.~\ref{fig:roi_tracking}(a)), where their velocity maps also showed the
largest speed increase. In a selected region along one such vessel, fewer of
the links of 3D-MHT were mismatched than those of the other two methods at both
reduced rates (Fig.~\ref{fig:roi_tracking}(b)). Thus, both the reconstructed
maps and the individual links of 3D-MHT changed least as the volume rate was
reduced.

\subsubsection{FSC-Derived Spatial Resolution}
\label{sec:results_fsc}
\begin{figure}[!t]
\centering
\includegraphics[width=\columnwidth]{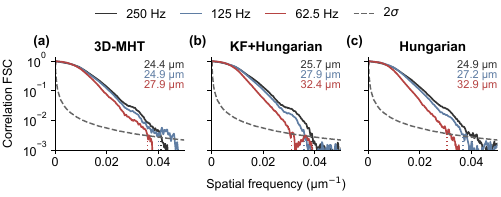}
\caption{FSC-derived spatial resolution for (a) 3D-MHT, (b)
KF+Hungarian, and (c) Hungarian. Curves are averaged over repeated random splits
of the tracks into halves. Labels give the mean resolution at the 2$\sigma$
crossing.}
\label{fig:fsc_tracking}
\end{figure}
At 250~Hz, the FSC-derived resolutions of the three methods were similar,
between 24.4 and 25.7~\textmu m (Fig.~\ref{fig:fsc_tracking}). These values
are close to the 23\,\textpm\,2~\textmu m reported in the original
study~\cite{chabouh20253d}.
At 62.5~Hz, the resolution was 27.9~\textmu m for 3D-MHT, compared with
32.4 and 32.9~\textmu m for KF+Hungarian and Hungarian. Thus, lowering the
volume rate coarsened the resolution of all three methods, but least that of
3D-MHT.

\subsubsection{Processing Speed}
\label{sec:results_speed}
Each volume contained about 100 detected microbubbles. Excluding the time to
read the volumes from disk, GPU localization processed about 9500 volumes per
second and 3D-MHT tracked the 250-Hz
data at about 42\,000 volumes per second on one CPU core, so the full
pipeline processed about 7800 volumes per second, 31 times the
250-Hz acquisition rate.

\begingroup
\color{nblue}
\section{Discussion}
\label{sec:discussion}
\endgroup
\restoreafterheading
This study shows that 3D-MHT tracks microbubbles more robustly than KF+Hungarian
and Hungarian tracking at reduced volume rates. In simulation with known
trajectories, 3D-MHT was the most accurate method in every tested condition,
and its margin over the other two methods grew as the volume rate decreased and
the concentration increased (Fig.~\ref{fig:simulation_accuracy}). In vivo,
where ground truth was unavailable, both its reconstructions and its individual
links changed least as the volume rate decreased. At one-quarter of the native
rate, 74\% of its links lay on its own 250-Hz tracks, compared with 60\%
for the other two methods (Table~\ref{tab:invivo_cross_rate}). Together, these
results suggest that 3D ULM can obtain reliable velocity measurements at
reduced volume rates, which would ease the hardware and data demands of
volumetric acquisition.

This robustness likely arises from the continuity of microbubble motion. A
real microbubble moves smoothly, so its direction and speed change little over
a few volumes, whereas a wrong link breaks this continuity. When microbubbles
move little between volumes, two volumes usually suffice to find the correct
link, consistent with the smallest differences in purity among the three
methods at 250~Hz and the lowest concentration
(Fig.~\ref{fig:simulation_accuracy}). As the volume rate
decreases, each microbubble travels farther between volumes, its search region
contains more detections, and several candidates can appear equally plausible
from two volumes alone. KF+Hungarian and Hungarian decide each link between two
consecutive volumes and cannot revise it later. In contrast, 3D-MHT judges each
candidate together with three other detections. It starts a track only when a
path stays consistent over four volumes, and it extends a track with the
candidate whose motion best agrees with the earlier detections of the track.
Because a lower volume rate and a higher concentration both add candidates,
this mechanism is consistent with the growth of the 3D-MHT margin under both
conditions. Both datasets showed a similar spatial pattern for KF+Hungarian and
Hungarian: speed errors were concentrated along the simulated trunk
(Fig.~\ref{fig:simulation_speed_error}), and mismatched links along large
vessels in vivo (Fig.~\ref{fig:roi_tracking}(a)). Prior studies have
likewise reported that inaccurate microbubble pairing degrades ULM velocity
estimation and that tracking becomes more difficult at reduced frame rates and
higher concentrations~\cite{huang2023acceleration,tang2020kalman}.

This multi-volume association remained computationally practical in 3D. In
MHT, the number of hypotheses grows exponentially from frame to
frame~\cite{kim2015multiple}, and each 3D search region contains more
candidates than a 2D one. Our method controls this computational burden through
three design choices. First, a fixed four-volume window and a limit of
$n_{\mathrm{near}}$ nearest candidates per step bound the number of hypotheses
generated from each starting detection. Second, older tracks receive priority
during extension, and only the remaining unassigned detections can initiate new
hypotheses. Third, hypothesis selection is performed independently within each
cluster of the conflict graph, reducing the size of the optimization problems.
The number of hypotheses therefore grows at most in proportion to the
number of detections. With batched GPU localization and a C++ tracker, the
full pipeline ran 31 times faster than the 250-Hz acquisition
(\hyperref[sec:results_speed]{Section~IV-B4}), fast enough for routine processing of long
volumetric acquisitions.

Accordingly, our method offers three practical benefits for 3D ULM by improving
tracking robustness at reduced volume rates. First, hardware limits the volume
rate, because a matrix array must be driven by several synchronized scanners or
multiplexed across
sub-apertures~\cite{mccall2023non, demeulenaere2022vivo, heiles2019ultrafast, chavignon20213d}.
By maintaining similar reconstructions at half the native volume rate and
showing the least degradation at one-quarter, our method could enable more
flexible acquisition designs with more sub-apertures, a larger field of view,
or simpler hardware. Second, halving the volume rate halves the data that must
be transferred, beamformed, and stored. For 3D-MHT, this saving came at little
cost, as its FSC resolution coarsened by only 0.5~\textmu m at 125~Hz
(Fig.~\ref{fig:fsc_tracking}) and its reconstructions changed least
(Table~\ref{tab:invivo_cross_rate}). Third, more accurate tracking yields more
accurate velocities. In simulation, 3D-MHT had the lowest speed RMSE in every
condition, and in vivo, at 62.5~Hz the mean speed of KF+Hungarian and Hungarian
rose by 35\% and 47\%, whereas that of 3D-MHT changed by 9\%
(Table~\ref{tab:invivo_cross_rate}). These changes in estimated velocity can
affect downstream flow-based measurements, consistent with the
frame-rate-dependent velocity bias reported in 2D ULM~\cite{guo2023frame}.

These gains matter for the potential clinical translation of 3D ULM. 2D ULM
has already imaged the brain vasculature of
patients~\cite{demene2021transcranial}, and our 2D MHT framework revealed
cerebrovascular remodeling in patients with traumatic brain
injury~\cite{li2026clinically}. Clinical 3D systems would face similar channel
limits and deeper targets, where the longer round-trip time of each
transmission further lowers the achievable volume rate. Tracking that remains
reliable at reduced volume rates could therefore help bring volumetric ULM to
patients.

This study has two main limitations. First, the simulations assumed steady
laminar flow and generated detections directly from known microbubble
positions, with added localization errors and false positives. They therefore
did not reproduce the full imaging and localization process or physiological
pulsatility. This simplified setting enabled controlled comparisons of tracking
accuracy using identical inputs and known trajectories. Second, the in vivo
evaluation relied on a single public dataset without ground-truth trajectories,
so performance was assessed through consistency across volume rates.
Nevertheless, the higher tracking accuracy in controlled simulations and
greater cross-rate consistency in vivo support the main conclusion that 3D-MHT
improves tracking robustness at reduced volume rates under the tested
conditions. Further validation should incorporate pulsatile flow simulations
and additional in vivo and clinical datasets acquired with different 3D probes.

\section{Conclusion}
Reliable microbubble tracking is crucial for accurate 3D ULM, especially at
reduced volume rates. We presented 3D-MHT, which combines ULM-specific gates
with multi-volume association over four volumes and, with batched GPU
localization, processes volumetric data faster than it is acquired. In
simulation, 3D-MHT was the most accurate of the three methods in all nine
conditions. Under the most demanding condition, its purity was 81\%, compared
with 61\% and 62\% for KF+Hungarian and Hungarian, respectively. In vivo, 3D-MHT
maintained more consistent vascular reconstructions, velocity estimates, and
microbubble associations across volume rates than the other two methods. By
improving tracking at reduced volume rates, our method could enable simpler
acquisition systems and reduce the data transfer, storage, and processing
requirements of 3D ULM. Collectively, these advances could bring volumetric ULM
closer to routine clinical assessment of microvascular structure and blood
flow.

\FloatBarrier
\makeatletter\g@addto@macro{\UrlBreaks}{\do a\do b\do c\do d\do e\do f\do g\do h\do i\do j\do k\do l\do m\do n\do o\do p\do q\do r\do s\do t\do u\do v\do w\do x\do y\do z\do 0\do 1\do 2\do 3\do 4\do 5\do 6\do 7\do 8\do 9}\makeatother
\Urlmuskip=0mu plus 1mu
\IEEEtriggeratref{37}
\bibliographystyle{IEEEtran}
\bibliography{bibtex/refs}
\end{document}